\documentclass[aps,pra,twocolumn,longbibliography]{revtex4-1}
\usepackage{amsmath,amsfonts,amssymb}
\usepackage{graphicx}
\newcommand{\bfr}{\mathbf{r}}

\newcommand{\bfR}{\mathbf{R}}
\usepackage{bm}

\begin{document}

\title{\large Exact virial relation linking kinetic correlation
and total energy for approximate density functionals}
\author{Raina Y. Xu}
\author{Viktor N. Staroverov}\email[Corresponding author. E-mail: ]{vstarove@uwo.ca}
\affiliation{Department of Chemistry, The University of Western Ontario,
London, Ontario N6A 5B7, Canada}

\date{\today}

\begin{abstract}

We show that the self-consistent total energy $E$ obtained with common
density-functional approximations obeys the virial relation $T_{\rm
s}+T_{\rm c}=-E$ for atoms and stationary molecular geometries in the
complete-basis-set limit, as though the functional were exact. Here,
$T_{\rm s}$ is the noninteracting kinetic energy and $T_{\rm c}$ is the
kinetic correlation energy defined by the uniform-coordinate-scaling
response of the correlation functional. Although approximate correlation
functionals are generally nonhomogeneous under this scaling, the
coordinate-scaling expression for $T_{\rm c}$ provides precisely
the kinetic--potential weighting required for the virial relation to
hold. For nonstationary molecular geometries, the relation includes
an additional nuclear-force term. It follows that, with sufficiently
flexible basis sets, $T_{\rm c}$ can be evaluated for approximate
density functionals directly from $E$, $T_{\rm s}$, and nuclear gradients
when necessary.

\end{abstract}

\maketitle

\section{Introduction}

In Kohn--Sham density-functional theory
(DFT)~\cite{Kohn.1965.PR.140.A1133}, the interacting kinetic
energy of electrons, $T$, does not appear explicitly. Instead,
it is represented by the sum of the noninteracting kinetic energy $T_{\rm
s}$ and a kinetic correlation contribution $T_{\rm c}$ absorbed into
the correlation functional. This contribution is not
specified explicitly and is defined in exact DFT as the
difference~\cite{Levy.1985.PRA.32.2010}
\begin{equation}
 T_{\rm c} = T - T_{\rm s}.  \label{eq:Tc_def}
\end{equation}
For the exact total energy $E$ at molecular geometries
with vanishing nuclear forces, the conventional virial theorem~\cite{Lowdin.1959.JMS.3.46}
gives $T=-E$, and hence~\cite{Nagy.1995.Chong.1,Nagy.2015.MP.113.1839}
\begin{equation}
 T_{\rm s}+T_{\rm c} = -E.
 \label{eq:virial}
\end{equation}

In approximate DFT, Eqs.~\eqref{eq:Tc_def} and \eqref{eq:virial} no
longer have the same immediate interpretation.  A density-functional
approximation (DFA) does not independently provide $T$, so
Eq.~\eqref{eq:Tc_def} cannot be used to define $T_{\rm c}$. Nor is
the validity of Eq.~\eqref{eq:virial} apparent for a typical DFA,
even with a suitable definition of $T_{\rm c}$ for the approximate
correlation functional $E_{\rm c}[\rho]$.  Although it has long been
known that certain simple DFAs can satisfy the virial theorem because
their kinetic- and potential-energy components have the requisite
homogeneous scaling~\cite{Sham.1970.PRA.1.969,Slater.1972.JCP.57.2389,%
Szasz.1975.ZN.30a.1516,Ghosh.1985.JCP.82.3307}, most approximate
forms of $E_{\rm c}[\rho]$ are neither homogeneous nor finite sums
of homogeneous terms. Small violations of Eq.~\eqref{eq:virial} by
standard DFAs have been observed in actual calculations
and attributed, at least in part, to errors in the correlation
functional~\cite{Rodriguez.2009.JCP.131.021101}.

The kinetic correlation energy implicit in a DFA is usually
extracted using a known property of the exact correlation
functional, namely, the Levy--Perdew virial
relation~\cite{Levy.1985.PRA.32.2010}:
\begin{equation}
 T_{\rm c}[\rho]=-E_{\rm c}[\rho]
 + \int v_{\rm c}(\bfr) \left[3\rho(\bfr)
 +\bfr\cdot\nabla\rho(\bfr)\right]\, d^3\bfr,
 \label{eq:LP}
\end{equation}
in which $v_{\rm c}(\bfr)=\delta E_{\rm c}[\rho]/\delta\rho(\bfr)$,
or its equivalent coordinate-scaling form~\cite{Levy.1985.PRA.32.2010}
\begin{equation}
 T_{\rm c}[\rho] = -E_{\rm c}[\rho] + \left.\frac{dE_{\rm c}[\rho_\lambda]}
 {d\lambda}\right|_{\lambda=1},
 \label{eq:Tcscale}
\end{equation}
where
\begin{equation}
 \rho_\lambda(\bfr)=\lambda^3\rho(\lambda\bfr).  \label{eq:rhoscale}
\end{equation}
The equivalence of Eqs.~\eqref{eq:LP} and \eqref{eq:Tcscale}
is algebraic and follows from the functional chain rule.

It is essential to distinguish the role of the Levy--Perdew relation
in exact and approximate DFT. In exact DFT, it is an identity
satisfied by the exact correlation functional. In approximate DFT,
it \textit{defines} the kinetic correlation component assigned to
the DFA at a chosen density. Kinetic correlation energies extracted
from DFAs through Eqs.~\eqref{eq:LP} or \eqref{eq:Tcscale}
at accurate \textit{ab initio} densities can be compared
with $T_{\rm c}$ reference values obtained through
Eq.~\eqref{eq:Tc_def}, where $T$ comes from the corresponding
\textit{ab initio} calculation and $T_{\rm s}$ from Kohn--Sham
inversion~\cite{Almbladh.1984.PRA.29.2322,Zhao.1994.PRA.50.2138,%
Morrison.1995.PRA.51.1980,Gritsenko.1995.PRA.52.1870,%
Gritsenko.1996.JCP.104.8535,Gritsenko.1996.IJQC.60.1375,%
Gritsenko.1997.JCP.107.5007,Wu.2003.JCP.118.2498,Liu.2006.JCP.125.174109,%
Borgoo.2012.JCP.136.034101,Mostafanejad.2019.PCCP.21.26492}.
Such comparisons are valuable diagnostics of
DFAs~\cite{Gorling.1993.PRB.47.1167,Zhao.1993.PRA.47.918,%
Sule.1996.CPL.259.69,Cruz.1998.JPCA.102.4911,Burke.1998.IJQC.70.583,%
Rodriguez.2009.JCP.131.021101,Luise.2025.arXiv.2506.14665}.

We show here that, despite the nonhomogeneous scaling of approximate
correlation functionals, the self-consistent total energy obtained with
essentially any conventional DFA exactly obeys Eq.~\eqref{eq:virial}
for atoms and stationary molecular geometries in the complete-basis-set
limit, as though the functional were exact. From Eq.~\eqref{eq:virial},
\begin{equation}
 T_{\rm c}=-E-T_{\rm s},
 \label{eq:Tc_direct}
\end{equation}
which provides a simpler route to $T_{\rm c}$ of DFAs than Eqs.~\eqref{eq:LP}
or \eqref{eq:Tcscale}. In other words, DFAs satisfy a virial relation
of the conventional form under the stated conditions, with $T_{\rm
s}+T_{\rm c}$ playing the role of $T$.

The validity of Eq.~\eqref{eq:Tc_direct} for DFAs is nontrivial. This
is underscored by the fact that Eq.~\eqref{eq:Tc_direct} does not
generally hold for non-self-consistent densities and, in a finite
basis set, can give a $T_{\rm c}$ value substantially different
from that of Eqs.~\eqref{eq:LP} and \eqref{eq:Tcscale}. A further
subtlety arises~\cite{Luise.2025.arXiv.2506.14665} in the interpretation
of $T_{\rm c}$ for orbital-dependent DFAs. We discuss these issues below.

\section{Theory}
\label{sec:theory}

The following argument applies to both exact and approximate density
functionals, including meta-generalized gradient approximations and
hybrid DFAs, and does not involve an interacting Hamiltonian.

\subsection{Derivation of the virial relation}
\label{subsec:derivation}

For a system of electrons in the field of nuclei, we write the total
energy as
\begin{equation}
 E=T_{\rm s}+V_\text{en}+V_{\rm nn}+E_J+E_{\rm x}+E_{\rm c},
 \label{eq:Edecomp}
\end{equation}
where $T_{\rm s}$ is noninteracting kinetic energy, $V_\text{en}$ is the
electron-nucleus attraction energy, $V_{\rm nn}$ is the
internuclear repulsion, $E_J$ is the electrostatic (Hartree)
energy of the density, $E_{\rm x}$ and $E_{\rm c}$ are, respectively,
the exchange and correlation contributions. We regard
$E$ as a functional of the Kohn--Sham (or generalized Kohn--Sham)
orbitals and an ordinary function of the nuclear coordinates:
\begin{equation}
 E = E[\{\phi_i\};\{\bfR_A\}].  \label{eq:E-args}
\end{equation}
The two sets of arguments of $E$ are treated as independent variables
in this formulation, even though the self-consistent orbitals depend
on the nuclear geometry.

We will obtain the desired virial relation by evaluating the
first derivative of $E$ along a uniform coordinate-scaling
path in two different ways and then equating the results. Following
L\"{o}wdin~\cite{Lowdin.1959.JMS.3.46}, we consider simultaneous
scaling of the electronic distribution and nuclear geometry. Under
this transformation, the spatial positions of all particles are scaled
by a factor $1/\lambda$, where $\lambda>0$.  The transformed nuclear
positions are simply
\begin{equation}
 \bfR_A^\lambda=\frac{\bfR_A}{\lambda}.
 \label{eq:Rscale}
\end{equation}
For the orbitals, the same spatial scaling corresponds to the inverse
transformation of their arguments, $\bfr\to\lambda\bfr$.
In addition, the orbitals are constrained to preserve normalization,
so their overall transformation is
\begin{equation}
 \phi_i^\lambda(\bfr)=\lambda^{3/2}\phi_i(\lambda\bfr).
 \label{eq:orbscale}
\end{equation}
The corresponding norm-preserving scaling of the electron density
is given by Eq.~\eqref{eq:rhoscale}.

There exists an alternative uniform scaling convention which
keeps the nuclear positions fixed and scales only the electronic
coordinates~\cite{Engel.2011}. Both conventions lead to the same final
result but differ in their treatment of the energy terms involving
nuclear coordinates.

To calculate the total energy $E$ at any point along the scaling path,
one must replace the arguments of $E$ by their scaled counterparts
given in Eqs.~\eqref{eq:Rscale} and \eqref{eq:orbscale}, but leave
dummy integration variables unchanged, since these do not represent
individual particle positions undergoing the scaling transformation.

One finds that the noninteracting kinetic energy scales quadratically with
$\lambda$~\cite{Engel.2011},
\begin{equation}
 T_{\rm s}^\lambda
 \equiv T_{\rm s}[\{\phi_i^\lambda\}]
 = \lambda^2T_{\rm s}[\{\phi_i\}].
 \label{eq:Tsscale}
\end{equation}
Within the scaling convention adopted here, the electron-nuclear term scales linearly:
\begin{align}
 V_\text{en}^\lambda
 & \equiv V_\text{en}[\rho_\lambda;\{\mathbf{R}_A^\lambda\}]
 = -\sum_A \int \frac{Z_A\lambda^3\rho(\lambda\bfr)}
 {|\bfr-\bfR_A/\lambda|}\,d^3\bfr \nonumber\\
 & = -\lambda\sum_A \int \frac{Z_A\rho(\bfr')}
 {|\bfr'-\bfR_A|}\,d^3\bfr' = \lambda V_\text{en},
\end{align}
where $\bfr'=\lambda\bfr$. The internuclear repulsion
scales in the same way:
\begin{equation}
 V_{\rm nn}^\lambda \equiv V_{\rm nn}[\{\bfR_A^\lambda\}]
 = \sum_{A<B} \frac{Z_A Z_B}{|\bfR_A/\lambda-\bfR_B/\lambda|}
 = \lambda V_{\rm nn}.
\end{equation}
The Coulomb energy also scales linearly,
\begin{equation}
 E_J^\lambda \equiv E_J[\rho_\lambda] = \lambda E_J[\rho],
\end{equation}
as does the exchange energy,
\begin{equation}
 E_\text{x}^\lambda \equiv E_\text{x}[\{\phi_i^\lambda\}]
 = \lambda E_\text{x}[\{\phi_i\}].
\end{equation}
The last relation is a property of the
exact exchange functional~\cite{Levy.1985.PRA.32.2010} and is built
into essentially all conventional exchange DFAs as an exact
constraint~\cite{Kaplan.2023.ARPC.74.193}.

The correlation term, however, does not
scale homogeneously with a single degree. For the exact functional,
this nonhomogeneity reflects the nontrivial change of the
minimizing interacting wavefunction under uniform density
scaling~\cite{Levy.1985.PRA.32.2010}. For DFAs, the detailed scaling
behavior depends on the approximation. 
In either case, the scaled correlation term has the property
\begin{equation}
 \left.\frac{dE_{\rm c}^\lambda}{d\lambda}\right|_{\lambda=1}
 =E_{\rm c}+T_{\rm c}, \label{eq:Ecscale_deriv}
\end{equation}
which follows from Eq.~\eqref{eq:Tcscale}---the definition of
$T_{\rm c}$ for a DFA and an exact identity for the exact correlation functional.

The scaled total energy now takes the form
\begin{equation}
 E^\lambda=\lambda^2T_{\rm s}
 +\lambda\left(V_\text{en}+E_J+E_{\rm x}+V_{\rm nn}\right)
 +E_{\rm c}^\lambda.
\label{eq:Escale}
\end{equation}
Differentiating this expression with respect to $\lambda$,
then setting $\lambda=1$, and using Eqs.~\eqref{eq:Edecomp} and
\eqref{eq:Ecscale_deriv} we obtain
\begin{equation}
 \left.\frac{dE^\lambda}{d\lambda}\right|_{\lambda=1}
 =E+T_{\rm s}+T_{\rm c},
\label{eq:Escale_deriv}
\end{equation}
which anticipates that $T_{\rm s}+T_{\rm c}$ should be equal to
$-E$ whenever this derivative vanishes.

Now let us evaluate the same derivative
$(dE^\lambda/d\lambda)_{\lambda=1}$ differently. Application
of the chain rule to Eq.~\eqref{eq:E-args} gives, assuming real
orbitals,
\begin{equation}
 \frac{dE^\lambda}{d\lambda}
 =\sum_i^\text{occ.}\int
 \frac{\delta E^\lambda}{\delta\phi_i^\lambda(\bfr)}
 \frac{d\phi_i^\lambda(\bfr)}{d\lambda}\,d^3\bfr
 +\sum_A\frac{\partial E^\lambda}{\partial\bfR_A^\lambda}
 \cdot\frac{d\bfR_A^\lambda}{d\lambda}.
 \label{eq:dEdl}
\end{equation}
At self-consistency, the total energy is stationary with respect
to orthonormality-preserving variations of the occupied orbitals.
An infinitesimal change of $\lambda$ in Eq.~\eqref{eq:orbscale}
generates such a variation. In a complete one-electron space,
the resulting orbital change lies within the variational space,
so the first term in Eq.~\eqref{eq:dEdl} vanishes at $\lambda=1$.
Furthermore,
\begin{equation}
 \left.\frac{d\bfR_A^\lambda}{d\lambda}\right|_{\lambda=1}
 =-\bfR_A.
 \label{eq:dRscale}
\end{equation}
It follows that
\begin{equation}
 \left.\frac{dE^\lambda}{d\lambda}\right|_{\lambda=1}
 =-\sum_A\bfR_A\cdot\nabla_A E.
 \label{eq:Escale_stationary}
\end{equation}

Finally, equating the right-hand sides of Eqs.~\eqref{eq:Escale_deriv} and
\eqref{eq:Escale_stationary} gives
\begin{equation}
 T_{\rm c}=-E-T_{\rm s} -\sum_A\bfR_A\cdot\nabla_AE.
 \label{eq:Tc_general}
\end{equation}
The nuclear-force term in Eq.~\eqref{eq:Tc_general} is independent
of the coordinate origin because translational invariance of
the total energy implies $\sum_A\nabla_A E=0$. 
For an atom with the nucleus at the origin and for a molecule at a
stationary geometry, this term vanishes entirely, and
Eq.~\eqref{eq:Tc_general} reduces to Eq.~\eqref{eq:Tc_direct}.
This completes the proof.

In exact DFT, where $T_{\rm s}+T_{\rm c}=T$, Eq.~\eqref{eq:Tc_general}
is equivalent to the molecular virial theorem of Ghosh and
Parr~\cite{Ghosh.1985.JCP.82.3307}. It is instructive to see why defining
$T_{\rm c}$ for a DFA through the coordinate-scaling relation derived
in exact DFT allows the virial theorem to hold for DFAs as well.

Whether exact or approximate,
the Kohn--Sham correlation energy $E_{\rm c}$ contains both kinetic
and potential contributions. Identifying the former with $T_{\rm c}$,
the latter is defined as
\begin{equation}
 U_{\rm c}=E_{\rm c}-T_{\rm c}.
\end{equation}
In terms of $T_{\rm c}$ and $U_{\rm c}$, the scaling relation of
Eq.~\eqref{eq:Ecscale_deriv} yields
\begin{equation}
 \left.\frac{dE_{\rm c}^\lambda}{d\lambda}\right|_{\lambda=1}
 =2T_{\rm c}+U_{\rm c}.
 \label{eq:Ecscale_partition}
\end{equation}
Thus, with $T_{\rm c}$ defined by Eq.~\eqref{eq:Tcscale},
the first-order scaling response of $E_{\rm c}$ weights the kinetic
and potential correlation contributions by factors of 2 and 1,
respectively, precisely as required by the virial relation.
The same 2-to-1 kinetic--potential weighting was previously identified by Averill
and Painter~\cite{Averill.1981.PRB.24.6795} within the local density
approximation, but not in the present general context.
Note that Eq.~\eqref{eq:Ecscale_partition} does not not imply that $E_{\rm c}^\lambda$ has a
global decomposition into components homogeneous of degrees 2 and 1, but
only that it has the following
first-order expansion about $\lambda=1$:
\begin{equation}
 E_{\rm c}^\lambda =\lambda^2T_{\rm c}+\lambda U_{\rm c}
 +{\cal O}[(\lambda-1)^2].
 \label{eq:Ecscale_local}
\end{equation}

\subsection{Finite-basis scaling defect}

The derivation of Eq.~\eqref{eq:Tc_general} assumes that the
infinitesimal uniform scaling of the occupied orbitals is an allowed
variation within the one-electron variational space. This is true in
a complete basis set. In a finite basis, self-consistency
guarantees stationarity only with respect to variations within the
finite span of the basis functions, which generally does not contain
the uniform-scaling direction. Consequently, the electronic contribution
to $(dE^\lambda/d\lambda)_{\lambda=1}$ may not vanish.

The origin of this finite-basis effect can be seen from the scaling
of the basis functions themselves.  Consider a primitive $s$-type
Gaussian-type orbital (GTO) centered on $\bfR_A$,
\begin{equation}
 f_A(\bfr)=e^{-\alpha|\bfr-\bfR_A|^2}.
\end{equation}
Under uniform coordinate scaling, the same transformation
as for the Kohn--Sham orbitals gives
\begin{equation}
 f_A^\lambda(\bfr) \propto e^{-\alpha |\lambda\bfr-\bfR_A|^2}
 =e^{-\alpha\lambda^2 |\bfr-\bfR_A^\lambda|^2}.
\end{equation}
Thus, the scaled Gaussian is centered on the scaled nuclear position
$\bfR_A/\lambda$, and its exponent changes from $\alpha$ to
$\alpha\lambda^2$. A finite basis set with fixed Gaussian exponents does
not, in general, contain the scaled function.

The failure of electronic variational stationarity along the
uniform-scaling direction in a finite basis set can be measured by
the quantity
\begin{equation}
 \Delta_{\rm B} = \left.\frac{dE^\lambda}{d\lambda}\right|_{\lambda=1}
 +\sum_A\bfR_A\cdot\nabla_AE,
 \label{eq:DeltaB}
\end{equation}
which is motivated by Eq.~\eqref{eq:Escale_stationary}
and vanishes in the complete-basis-set limit.
Using the scaling derivative of the total energy,
Eq.~\eqref{eq:Escale_deriv}, this quantity can be equivalently
expressed as
\begin{equation}
 \Delta_{\rm B}
 =T_{\rm c}^{\rm LP}-T_{\rm c}^{\rm direct},
 \label{eq:direct_LP}
\end{equation}
where $T_{\rm c}^{\rm LP}$ and $T_{\rm c}^{\rm direct}$ denote the values
obtained from Eqs.~\eqref{eq:Tcscale} and \eqref{eq:Tc_general}, respectively.

\subsection{Interpretation within the generalized Kohn--Sham scheme}

The virial relation derived above also applies within the
generalized Kohn--Sham (GKS) scheme~\cite{Seidl.1996.PRB.53.3764,
Perdew.2017.PNAS.114.2801,Garrick.2020.PRX.10.021040} for
orbital-dependent DFAs, but requires a different interpretation of the
kinetic-energy components, as emphasized recently in the context of
the machine-learned Skala functional~\cite{Luise.2025.arXiv.2506.14665}.

In Kohn--Sham theory, the noninteracting kinetic energy can
be defined by the constrained search~\cite{Lieb.1983.IJQC.24.243}
\begin{equation}
 T_{\rm s}[\rho]=\min_{\Phi\to\rho}
 \langle\Phi|\hat T|\Phi\rangle,
 \label{eq:Ts_KS}
\end{equation}
where $\Phi$ is a Slater determinant yielding the density $\rho$.
Because the Kohn--Sham effective potential is multiplicative, the
self-consistent Kohn--Sham determinant realizes this minimum for
its density. In GKS theory, the effective one-electron
potential is generally nonmultiplicative, so the self-consistent
GKS determinant $\Phi^{\rm GKS}$ does not necessarily minimize
the expectation value of $\hat{T}$ at fixed density. Consequently, the GKS
kinetic energy
\begin{equation}
 T_{\rm s}^{\rm GKS}
 =\langle\Phi^{\rm GKS}|\hat T|\Phi^{\rm GKS}\rangle
 \label{eq:Ts_GKS}
\end{equation}
satisfies $T_{\rm s}^{\rm GKS}\geq T_{\rm s}[\rho]$.
At the exact level, this implies $T_{\rm c}^{\rm GKS}\leq
T_{\rm c}$, so that $T_{\rm c}^{\rm GKS}$, unlike $T_{\rm c}$,
can be negative~\cite{Luise.2025.arXiv.2506.14665}.

If the kinetic correlation energy of orbital-dependent DFAs
is again defined by the Levy--Perdew scaling relation,
\begin{equation}
 T_{\rm c}^{\rm GKS}
 = \left.\frac{dE_{\rm c}[\{\phi_i^\lambda\}]}
 {d\lambda}\right|_{\lambda=1} -E_{\rm c},
 \label{eq:Tc_GKS_scale}
\end{equation}
then the argument of Sec.~\ref{subsec:derivation} carries over,
with $T_{\rm s}$ replaced by $T_{\rm s}^{\rm GKS}$, and yields,
at self-consistency in the complete-basis-set limit,
\begin{equation}
 T_{\rm c}^{\rm GKS} =-E-T_{\rm s}^{\rm GKS}
 -\sum_A \bfR_A \cdot\nabla_A E.
 \label{eq:Tc_general_GKS}
\end{equation}
Where nuclear gradients are available or known to vanish,
the last expression is easier to apply than Eq.~\eqref{eq:Tc_GKS_scale}.

\section{Numerical Illustrations}
\label{sec:results}

The numerical results reported below test the virial relation of
Eq.~\eqref{eq:Tc_direct} and use kinetic correlation energies to probe
representative DFAs.

\subsection{Computational methodology}

All calculations were carried out using the \textsc{gaussian}
program~\cite{GDV-I.13} locally modified to evaluate functional
derivatives needed in Eq.~\eqref{eq:LP}. The complete-basis-set limit
was approximated using the universal Gaussian basis set (UGBS) of de
Castro and co-workers~\cite{Castro.1998.JCP.108.5225} augmented with
one additional polarization function for each exponent (UGBS1P),
as implemented in \textsc{gaussian}. UGBS1P augments UGBS with one
polarization function of the next higher angular momentum.  For the
closed-shell atoms considered here, UGBS1P and UGBS give identical
results to the reported precision, and UGBS was used for efficiency. A
large integration grid with 999 radial and 974 angular points was used
to reduce quadrature errors. For molecules, geometries were optimized
separately for each DFA, using the same functional and basis set as in
the subsequent $T_{\rm c}$ calculation.

\subsection{Validation and basis-set convergence}

We first compare the direct and Levy--Perdew evaluations
of $T_{\rm c}$ in finite basis sets of
varying flexibility. For this purpose, we use the BLYP
functional~\cite{Becke.1988.PRA.38.3098,Lee.1988.PRB.37.785},
whose multiplicative correlation potential permits conventional
evaluation of $T_{\rm c}$ by Eq.~\eqref{eq:LP}.

\begin{table*}
\caption{BLYP kinetic correlation energies $T_{\rm c}$ (in $E_\text{h}$)
obtained through the direct expression of Eq.~\eqref{eq:Tc_direct} and
the Levy--Perdew (LP) virial relation of Eq.~\eqref{eq:LP} using
several basis sets, including fully decontracted def2-TZVP,
denoted as u-def2-TZVP.}
\label{tab:1}
\begin{ruledtabular}
\begin{tabular}{lcccccccc}
System &
\multicolumn{2}{c}{def2-TZVP} &
\multicolumn{2}{c}{u-def2-TZVP} &
\multicolumn{2}{c}{def2-QZVP} &
\multicolumn{2}{c}{UGBS1P} \\ \cline{2-3} \cline{4-5} \cline{6-7} \cline{8-9}
& Direct & LP & Direct & LP & Direct & LP & Direct & LP \\ \hline
\multicolumn{9}{c}{Atoms} \\
He  & 0.0250 & 0.0335 & 0.0245 & 0.0335 & 0.0328 & 0.0332 & 0.0332 & 0.0332 \\
Be  & 0.0744 & 0.0614 & 0.0641 & 0.0615 & 0.0610 & 0.0614 & 0.0614 & 0.0615 \\
Ne  & 0.3119 & 0.2843 & 0.2709 & 0.2844 & 0.3467 & 0.2837 & 0.2836 & 0.2836 \\
Mg  & 0.9140 & 0.3406 & 0.3614 & 0.3408 & 0.9229 & 0.3405 & 0.3408 & 0.3408 \\
Ar  & 0.6365 & 0.5725 & 0.5656 & 0.5727 & 0.7382 & 0.5721 & 0.5719 & 0.5720 \\
Ca  & 1.2475 & 0.6320 & 0.6666 & 0.6325 & 1.6236 & 0.6320 & 0.6324 & 0.6324 \\
Zn  & 2.8658 & 1.1539 & 1.2688 & 1.1542 & 3.4342 & 1.1540 & 1.1527 & 1.1542 \\
Kr  & 4.3964 & 1.4312 & 1.5529 & 1.4318 & 4.5153 & 1.4313 & 1.4312 & 1.4315 \\
\multicolumn{9}{c}{Molecules (optimized geometries)} \\
H$_2$  & 0.0318 & 0.0265 & 0.0293 & 0.0265 & 0.0269 & 0.0266 & 0.0265 & 0.0265 \\
LiH    & 0.0607 & 0.0588 & 0.0573 & 0.0588 & 0.0632 & 0.0589 & 0.0589 & 0.0589 \\
N$_2$  & 0.3490 & 0.3257 & 0.3300 & 0.3259 & 0.3430 & 0.3260 & 0.3257 & 0.3256 \\
CO     & 0.3599 & 0.3279 & 0.3375 & 0.3280 & 0.3547 & 0.3280 & 0.3278 & 0.3279 \\
HF     & 0.2612 & 0.2579 & 0.2294 & 0.2580 & 0.2793 & 0.2573 & 0.2570 & 0.2569 \\
H$_2$O & 0.2256 & 0.2317 & 0.2045 & 0.2318 & 0.2432 & 0.2313 & 0.2310 & 0.2309 \\
NH$_3$ & 0.2059 & 0.2069 & 0.1910 & 0.2070 & 0.2141 & 0.2067 & 0.2066 & 0.2064 \\
CH$_4$ & 0.2111 & 0.1841 & 0.1915 & 0.1842 & 0.1925 & 0.1843 & 0.1843 & 0.1843 \\
\end{tabular}
\end{ruledtabular}
\end{table*}

Table~\ref{tab:1} summarizes these calculations for eight closed-shell
atoms and an equal number of small molecules. The decisive results are
those obtained with the large UGBS1P basis set described above. In all
cases, the direct and Levy--Perdew values agree closely, providing
direct numerical support for the predicted basis-set-limit equivalence
of Eqs.~\eqref{eq:LP} and \eqref{eq:Tc_direct}.

In the smaller basis sets, the behavior of the two expressions for
$T_{\rm c}$ is quite different. The Levy--Perdew values are relatively
insensitive to basis set, whereas the direct values can vary strongly
and nonmonotonically. For example, replacing def2-TZVP by the nominally
larger def2-QZVP increases the discrepancy for six of the eight
atoms and four of the eight molecules in Table~\ref{tab:1}.  The role of
basis-set contraction is especially revealing. Upon full decontraction
of def2-TZVP, all large discrepancies observed in the original basis set
decrease dramatically. Even selective partial decontraction can have a
large effect. For example, the def2-TZVP basis set for Ca contains three
$s$-, two $p$-, and one $d$-type contracted GTOs. Decontracting only
the tightest $s$- and $p$-type functions changes the direct $T_{\rm
c}$ from 1.2475 to 0.4693 $E_\text{h}$, whereas decontracting instead
the second-tightest $s$- and $p$-type functions raises it to 1.3117
$E_\text{h}$, and decontracting the $d$-type GTO has essentially
no effect. (These partial decontraction results are not shown in
Table~\ref{tab:1}.) 

The strong dependence on which contractions are released
indicates that the finite-basis scaling defect is governed
primarily by insufficient radial flexibility in specific
contracted functions rather than by basis-set size alone.
Such sensitivity of Eq.~\eqref{eq:Tc_direct} to finite-basis
incompleteness has a close precedent in studies of the conventional
virial theorem~\cite{Lowdin.1959.JMS.3.46,Lehd.1991.JCC.12.1089,%
Rosas-Garcia.2003.JCP.118.2491}, where virial errors have long been
known not to decrease monotonically with increasing basis size or
polarization~\cite{Ichikawa.1988.BCSJ.61.1837}.

\subsection{Kinetic correlation energies of representative DFAs}

The virial relation derived above makes $T_{\rm c}$ readily
available from routine density-functional calculations, provided
a sufficiently large basis set is employed. This is particularly
useful for orbital-dependent DFAs treated within the GKS framework,
for which kinetic correlation energies are rarely reported. A
recent exception is the work on the machine-learned Skala
functional~\cite{Luise.2025.arXiv.2506.14665}, where $T_{\rm c}^{\rm
GKS}$ values were determined according to Eq.~\eqref{eq:Tc_GKS_scale}
by numerical differentiation with respect to $\lambda$.  Here, we
use the virial relation to evaluate kinetic correlation energies for
established meta-GGA and hybrid approximations.

For comparison, we consider representative DFAs from the first
four rungs of Jacob's ladder~\cite{Perdew.2001.VanDoren.1},
namely, the local-density approximation (LDA) with Perdew--Wang
correlation~\cite{Perdew.1992.PRB.45.13244}, the PBE generalized-gradient
approximation (GGA)~ \cite{Perdew.1996.PRL.77.3865}, the TPSS
meta-GGA~\cite{Tao.2003.PRL.91.146401}, and the PBE0 global
hybrid~\cite{Ernzerhof.1999.JCP.110.5029}.  Each value was obtained from
a self-consistent calculation with the corresponding functional. For
molecules, the geometry was optimized separately with the same
functional.

\begin{table}
\caption{Kinetic correlation energies (in $E_\text{h}$) obtained
for representative exchange-correlation functionals
using Eqs.~\eqref{eq:Tc_general}
and \eqref{eq:Tc_general_GKS} in the UGBS1P basis set.
Reference Kohn--Sham values for exact densities are included where available.}
\label{tab:2}
\begin{ruledtabular}
\begin{tabular}{lccccc}
 & \multicolumn{2}{c}{$T_{\rm c}$} & \multicolumn{2}{c}{$T_{\rm c}^\text{GKS}$}
 & \\ \cline{2-3} \cline{4-5}
System & LDA & PBE & TPSS & PBE0 & Ref. $T_{\rm c}$\footnotemark[1] \\ \hline
\multicolumn{6}{c}{Atoms} \\
He & 0.0671 & 0.0370 & 0.0379 & 0.0372 & 0.037 \\
Ne & 0.4932 & 0.3038 & 0.3056 & 0.3048 & 0.303 \\
Ar & 0.9723 & 0.6126 & 0.6135 & 0.6132 & 0.663 \\
Kr & 2.3227 & 1.5725 & 1.5721 & 1.5732 &  \\
\multicolumn{6}{c}{Molecules (optimized geometries)} \\
H$_2$   & 0.0528 & 0.0345 & 0.0337 & 0.0347 & 0.0330 \\
CO      & 0.6122 & 0.3756 & 0.3775 & 0.3768 & 0.3133 \\
H$_2$O  & 0.4235 & 0.2708 & 0.2718 & 0.2721 & 0.2376 \\
Benzene & 1.6928 & 1.0916 & 1.0901 & 1.0948 &  \\
\end{tabular}
\end{ruledtabular}
\footnotetext[1]{From Ref.~\citenum{Liu.2006.JCP.125.174109} for atoms
and from Ref.~\citenum{Mostafanejad.2019.PCCP.21.26492} for molecules.}
\end{table}

Table~\ref{tab:2} shows that LDA gives substantially larger
kinetic correlation energies than the other three approximations and
overestimates the available reference Kohn--Sham values, consistent with
earlier observations~\cite{Sule.1996.CPL.259.69,Cruz.1998.JPCA.102.4911}.
In contrast, PBE, TPSS, and PBE0 give remarkably similar results.
This similarity is somewhat surprising, even considering that PBE0 uses
PBE correlation unchanged, while TPSS retains much of the form of PBE
correlation. The functionals still differ in their treatment of exchange
and yield different self-consistent orbitals. Moreover, the correlation
potential is multiplicative for PBE and PBE0 but nonmultiplicative for
TPSS in the GKS framework. In any case, the similarity of these $T_{\rm
c}$ and $T_{\rm c}^\text{GKS}$ values does not necessarily imply their
accuracy, nor does it appear to be related to the overall accuracy of
the approximations. In particular, the generally higher accuracy of PBE0
compared to PBE as a general-purpose functional is not accompanied by
an appreciable improvement in kinetic correlation energies.

\vspace*{-1ex}
\section{Conclusion}

If the kinetic correlation energy $T_{\rm c}$ of common DFAs is
defined by the Levy--Perdew relation of Eq.~\eqref{eq:Tcscale},
then the virial relation $E=-(T_{\rm s}+T_{\rm c})$ holds exactly in
the complete-basis-set limit for atoms and molecules at geometries
with vanishing nuclear forces. This result is counterintuitive
because approximate correlation functionals are not generally
composed of contributions homogeneous of degrees 1 and 2. It
holds because the virial relation requires only the appropriate
2-to-1 kinetic-to-potential weighting of the derivative $(dE_{\rm
c}^\lambda/d\lambda)_{\lambda=1}$, which is precisely what the
definition of $T_{\rm c}$ by Eq.~\eqref{eq:Tcscale} provides.

The formula $T_{\rm c}=-E-T_{\rm s}$ is not exact in finite basis sets,
and its convergence to the complete-basis-set limit differs from that
of the total energy, as is also observed for the conventional virial
theorem. The finite-basis-set defect found here can be substantial in
contracted Gaussian basis sets but can be reduced by decontraction.

For orbital-dependent DFAs treated within generalized Kohn--Sham
theory, the virial relation retains the same form with $T_{\rm s}$
replaced by $T_{\rm s}^{\rm GKS}$. Range-separated and local hybrids
may require separate consideration of their scaling properties. For the
broad class of DFAs considered here, however, the kinetic correlation
energy can be obtained directly from the self-consistent total energy
and the corresponding noninteracting kinetic energy, without evaluating
a correlation potential or an explicit coordinate-scaling derivative.

\subsection*{Acknowledgments}

This work was supported by the Natural Sciences and Engineering
Research Council of Canada (NSERC) through the Discovery Grants Program
(Application RGPIN-2026-06670).

%
%
\subsection*{Data availability}

The data that support the findings of this study are contained within
the article and can be reproduced using the computational procedures
described in the text.

%

\end{document}